# Twist-assisted optical resolution of magnetic polymorphs in 2D antiferromagnet CrSBr

Varghese Alapatt[1§], Andrey Rybakov[1§], Francisco Marques-Moros[1], Clara Miranda-Pérez[1], Carla Boix-Constant[1], Samuel Manas-Valero[1], Josep Canet-Ferrer[1]*, Eugenio Coronado[1]*

*[1]Instituto de Ciencia Molecular (ICMol), Universidad de Valencia, Paterna, Spain*

[§]Equally contributed

## Abstract

Twist engineering in two-dimensional (2D) magnets provides a powerful route to tailor their electronic and magnetic properties, yet its impact on intermediate spin configurations and magnetic polymorphs remains largely unexplored. Here, we demonstrate that an orthogonally twisted mono–trilayer heterostructure of the A-type antiferromagnet CrSBr enables the direct optical identification and control of magnetic polymorphs arising from intermediate spin-flip transitions. Using polarization-resolved photoluminescence, we show that interfacial exchange with the twisted monolayer lifts the degeneracy of mixed-state polymorphs in the trilayer, resulting in their optical identification and the emergence of distinct, metastable hysteretic states. The modified spin-flip sequence and associated hysteresis are captured by spin-lattice energy calculations, which reveal a twist-induced symmetry breaking of otherwise degenerate configurations. These results establish ‘twist’ as a robust handle to access and deterministically manipulate hidden magnetic states in layered antiferromagnets, opening new avenues for polymorph-based spintronic and memory functionalities.

---

## Introduction

Two-dimensional (2D) layered antiferromagnets (AFMs) offer a versatile platform for accessing to a precise engineering and modulation of their magnetic states, enabling advanced functionalities in spin valves, magnetic tunnel junctions, and a broad range of spintronic devices.[1-8] The interplay between the intralayer ferromagnetic (FM) and interlayer antiferromagnetic (AFM) exchange in A-type antiferromagnets, enables control over the magnetization of layers via external electric and/or magnetic fields,[2-4,9-13] strain engineering,[14-16] and stacking order.[17,18] Among these approaches, introducing a twist angle between layers has proven to be highly effective in tuning magnetism of these van der Waals (vdW) heterostructures.[19-23] In the case of vdW magnets with strong in-plane uniaxial anisotropy, a 90° twist angle maximizes the misalignment between the easy magnetization axes of the coupled layers, giving rise to the emergence of novel magnetic configurations.[24-26]

CrSBr (Figure 1a) is particularly well-suited for investigating this orthogonal twist model due to its strong in-plane uniaxial anisotropy,[27-30] air stability,[30-32] and strong interplay between optical emission and magnetism.[33-35] This anisotropy is reflected in the axis dependent magnetic response and rectangular exfoliated flakes elongated along the intermediate axis ($\hat{a}$ axis) and with short side along the easy axis ($\hat{b}$ axis). Previous studies on orthogonally twisted CrSBr layers have revealed intriguing phenomena, such as multi-step magnetization switching in monolayer-monolayer systems[24] and giant tunneling magnetoresistance in bilayer-bilayer systems,[25] highlighting their potential for memory applications. These findings, primarily based on transport measurements, suggest the formation of domain walls at the twisted interfaces, a hypothesis that has recently been corroborated by nitrogen-vacancy (NV) microscopy.[36] However, previous studies have often treated odd-layered CrSBr as effective ferromagnets, focusing primarily on the uncompensated ferromagnetic layer as the dominant contributor to the magnetic response.[31,36] While this approximation successfully captures the net magnetization relevant to many transport measurements, it does not explicitly account for the intermediate spin-flip states (mixture of AFM and FM configurations)[33,37-42] and their associated magnetic polymorphs (magnetic states with distinct spin configurations but identical net magnetization).[43] These polymorphs, particularly in mixed states, govern the nature of interfacial interactions in twisted systems (Figure 1c). The simplified description is largely motivated by the experimental probes employed. Although magnetoresistance measurements can efficiently detect changes in magnetization, the underlying spin configuration may not be uniquely resolved from the transport response alone [33,35,44-46], while microscopic techniques like magnetic force microscopy [47] and NV center microscopy[48,49], have limited sensitivity to distinguishing magnetic polymorphs with nearly identical stray-field signatures.

In this work we investigate how the twist-induced interfacial exchange influences the intermediate spin flip sequence and the formation of magnetic polymorphs. We study an orthogonally twisted mono-trilayer heterostructure of CrSBr as a minimal system that simultaneously hosts intermediate spin-flip states (in trilayer) and twist-induced interfacial exchange (from the monolayer). We show that the coupling to the twisted monolayer lifts the degeneracy of magnetic polymorphs that emerge during intermediate spin-flip transitions in the trilayer, allowing their optical identification. Moreover, the twist-induced interaction reshapes the spin-flip sequence, giving rise to emergent, metastable hysteretic states across distinct magnetic field regimes. These results establish a direct link between interfacial exchange and polymorph stability, positioning twist engineering as a general strategy to access, resolve, and deterministically control hidden magnetic configurations in layered AFMs.

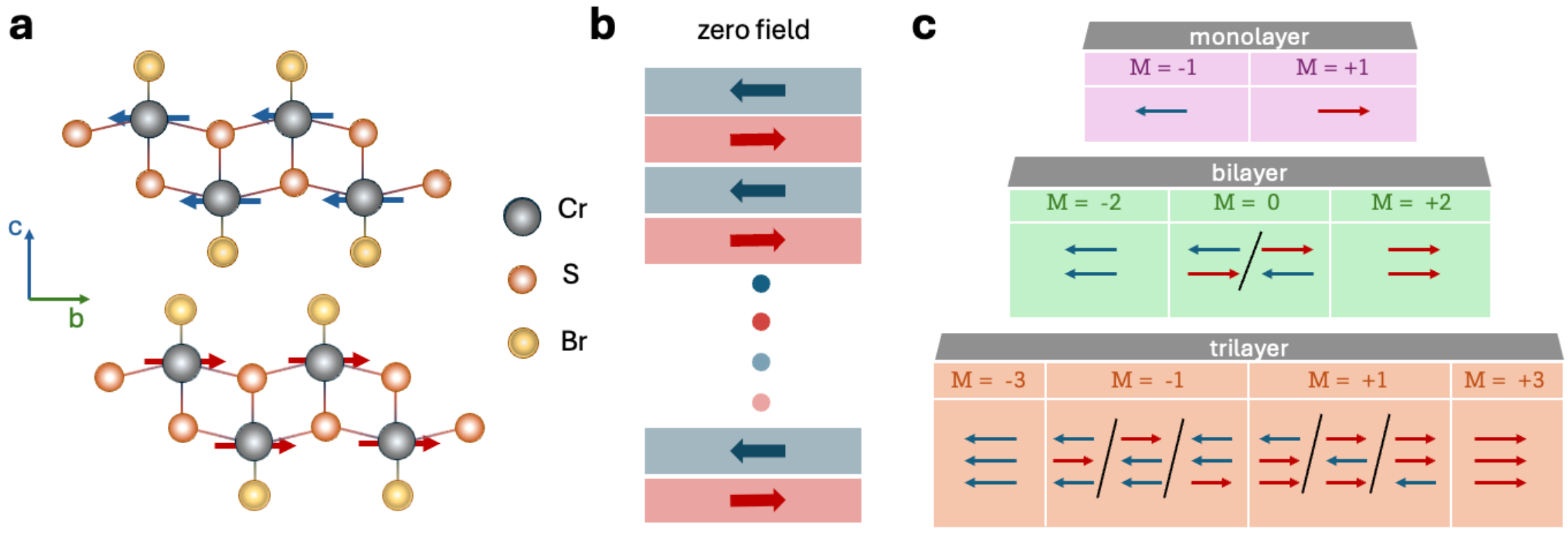

**Figure 1**. (a) Crystal structure of the layered magnetic semiconductor CrSBr. (b) Illustration of the antiferromagnetic order in few-layer CrSBr at zero field. (c) A table of all possible spin configurations during magnetic field sweep along the easy axis ($\hat{b}$) for mono, bi and trilayer CrSBr. The magnetic states are classified based on their total magnetization (M); the states with identical M value form a set of magnetic polymorphs.

## General magneto-optical signatures of mono-, bi- and trilayer CrSBr

To illustrate the magneto-optical signature of CrSBr, it is essential to examine first the magnetic behavior of pristine mono-, bi-, and trilayer systems, since they capture the three possible magnetic scenarios offered by CrSBr. Thus, the monolayer is a ferromagnet, while bilayer and trilayer are a fully compensated antiferromagnet, and an uncompensated antiferromagnet, respectively. Thicker layer systems can be understood as an extension of these systems. Figure 2 summarizes the photoluminescence (PL) response during a magnetic field sweep along the easy magnetization axis of these three systems, which is already very well documented in the literature on CrSBr.[27,33,35,37] Monolayer CrSBr behaves as a ferromagnet with dual magnetic states, denoted as ‘←’ (M = -1) and ‘→’ (M = +1) at zero field, which can be switched between each other via spin flips by an external magnetic field applied along the easy axis, $\hat{b}$. Figures 2a–c show that the PL signal remains unchanged throughout the entire magnetic-field sweep, however, since the monolayer retains its last saturated state configuration, the two ground-state configuration can be distinguished depending on the direction of the initial saturation field. In the pristine bilayer, due to interlayer AFM exchange, we have a compensated AFM ground state with two zero-field magnetic polymorphs: ‘← →’ (M = 0) and ‘→ ←’ (M = 0). When an external magnetic field is applied along the easy axis, a spin-flip transition brings both layers into a FM configuration, yielding two magnetic states: ‘← ←’ (M = -2) or ‘→ →’ (M = +2) Figure 2d-f shows how the PL signal changes across the metamagnetic transition. Note that there is no possibility of intermediate flip states in bilayer.

In the case of the pristine trilayer, the ground state remains AFM but with a net magnetization of +1 or –1. This arises because an uncompensated layer retains its magnetization after the initial field saturation, leading to either ‘← → ←’ (M = -1) or ‘→ ← →’ (M = +1) in the ground state. Moreover, mixed states (a mix of FM and AFM) arising from intermediate flips [37] can be formed. Figure 2g-i shows the variations in the PL signal across different states stemming from differences in electron localization, with the strongest localization in the AFM state, followed by the mixed state, and the FM configuration with the lowest localization. As a result, the excitons formed in the AFM, FM, and mixed states have different mobilities and recombination probabilities, resulting in distinct PL intensities. The intermediate flips present an intriguing sequence of magnetic configurations with magnetic polymorphs forming at magnetic transitions. For instance, the state M= -1 may have three possible magnetic configurations (see Figure 1c): ‘← → ←’ (AFM), ‘← ← →’ (Mixed), and ‘→ ← ←’(Mixed). The M = -1 AFM state is formed either by flipping the spin of the central layer in the ‘← ← ←’ (M = -3) state, or by flipping the spins of the two external layers in the ‘→ → →’ (M = +3) state (Figure 2h). On the other hand, the two M = -1 mixed states are formed by flipping the spin of the top layer, or the bottom one, in the ‘← ← ←’ (M = -3) state (Figure 2h). As both mixed-state polymorphs are formed at the exact same transition, they cannot be distinguished from optical measurements.

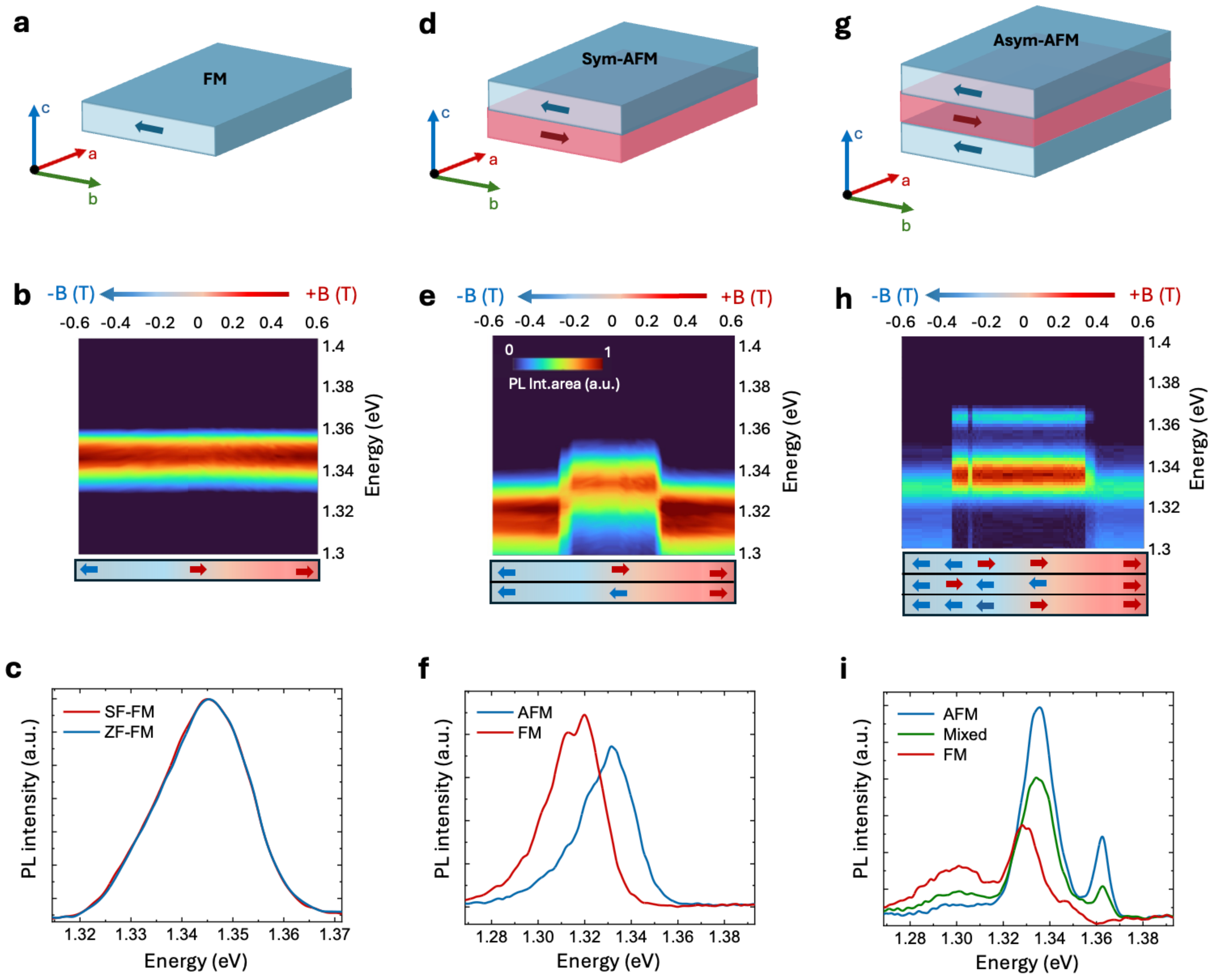

**Figure 2.** (a), (d), and (g): An illustration of a monolayer, bilayer, and trilayer CrSBr respectively, with the possible spin orientations at zero field for each layer. (b), (e) and (h): The color plot depicts the magneto-optic response of pristine monolayer, bilayer, and trilayer CrSBr (respectively) along the magnetic easy axis, where the color bar represents the integrated intensity. Below each plot are the spin orientations corresponding to the different magnetic states in the plots. (c), (f) and (i) Representative PL signal from each magnetic state in monolayer, bilayer, and trilayer CrSBr (respectively). Blue and red spectra in (g) correspond to the FM state at zero field and saturation field (respectively). Blue and red spectra in (h) correspond to AFM and FM state in bilayer CrSBr. Blue, green, and red spectra in (i) correspond to AFM, mixed, and FM state in trilayer CrSBr. Note that all spectra are measure at ~6K.

## Modified hysteretic response in mono-trilayer CrSBr heterostructure

In this situation we fabricate a heterostructure formed by an orthogonally twisted monolayer deposited on top of a trilayer of CrSBr (Figure 3). This heterostructure is employed to investigate the magnetic interactions at the mono-trilayer interface, and its impact on the intermediate spin flips and the formation of polymorphs in the trilayer. CrSBr flakes are mechanically exfoliated, integrated into a vdWs heterostructure over a silicon substrate and encapsulated by hexagonal boron nitride (h-BN) in an inert atmosphere (See Methods). Because of the orthogonal alignment, the magnetic field applied along the easy axis of the trilayer CrSBr will correspond to the intermediate axis of the monolayer, and the other way around. Thanks to this, we can induce different ferromagnetic states in the trilayer (M =

3 and M = -3) without fully flipping the ferromagnetic monolayer, which experiences only spin canting. This configuration allows the selective study of the trilayer signal by filtering the linearly polarized PL emission along its easy axis (the $\hat{b}$-axis), as the PL is fully polarized in this direction. We focus our study mainly on two regions of the sample, labelled as 3L for the reference trilayer (pink shaded area) and T for the first twisted interface region (green shaded area) in Figure 3a. In 3L, the sample exhibits the expected behaviour of a normal trilayer. Figure 3b shows the dependence of the PL intensity on the in-plane magnetic field, with the red and blue curves corresponding to the forward (increasing) and backward (decreasing) field sweeps along the easy axis of the trilayer. A clear hysteresis appears at both AFM–FM transitions, indicating an energy barrier between the antiferromagnetic and ferromagnetic stacking configurations. In order to check if the same is true for the intermediate transition, we carry out the same magnetic field cycle but only up to the formation of mixed state for positive field (c.a. 0.28 T) (Figure 3c**)**. Interestingly, there is a much wider hysteresis opening at the intermediate transition, highlighting the metastability of the mixed state.

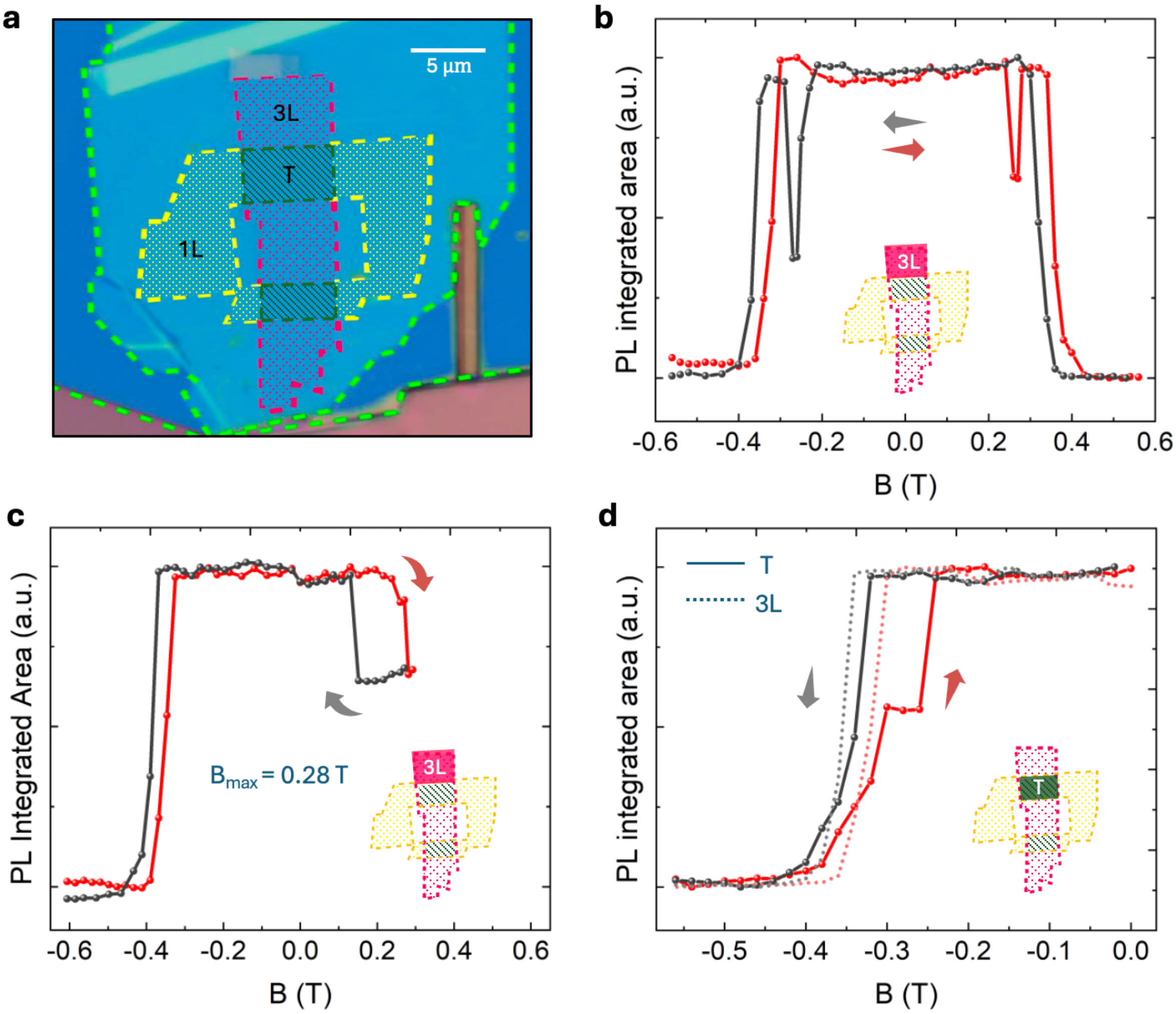

**Figure 3**. (a) Optical micrograph of the sample. The trilayer region is outlined with a pink dashed line, while the monolayer regions are marked with yellow dashed lines. The entire sample is encapsulated by hexagonal boron nitride (h-BN), indicated by light-green dashed lines. Two overlapping regions of monolayer/trilayer, labelled T, are highlighted with dark-green dashed lines. (b–d) Integrated photoluminescence (PL) intensity as a function of magnetic field applied along the easy axis of the trilayer. Red curves correspond to magnetic field sweeps from negative to positive, while blue curves

represent sweeps from positive to negative fields. Insets highlights the specific regions from which the measurements were taken. (b) Plot of integrated PL intensity as a function of magnetic field for the full magnetic field cycle from negative to positive field saturation and back, measured in the reference trilayer. (c) Same for the magnetic field cycle from negative field saturation to an intermediate state near 0.28 T and back, measured in the reference trilayer. (d) Same plot for the magnetic field cycle from negative field saturation to zero field and back, measured in the T region. The corresponding measurement from the reference trilayer is shown as a dotted line for comparison.

The system is reminiscent to previous works of our group on orthogonally twisted CrSBr heterostructures, where we had observed unexpected multi-step magnetization switches in magnetotransport measurements, that were metastable and exhibited important magnetic hysteresis openings.[24,26] Here, we turn our attention to the twisted interface area (region T in Figure 3a), where we carry out a series of magnetic field cycles starting from an initial saturation at negative fields by sequentially increasing the maximum positive field applied. The initial set of measurements is summarized in Figure S1. To better understand and compare how the AFM-FM transition and the associated hysteresis of the trilayer is affected by the twisted monolayer on top, we focus on the magnetic cycle from the twisted interface for the maximum positive field set at 0 T (Figure 3d). Two crucial differences can be observed. First, in the twisted heterostructure this trilayer requires slightly larger fields to saturate than the reference trilayer. This can be attributed to the influence of the gradual spin reorientation in the adjacent orthogonal monolayer, which itself requires higher fields for saturation. Second, the emergence of a step like transition in the twisted system between the FM to AFM transition, like the steps observed in magnetotransport, leads a much broader hysteresis. These steps could indicate the formation of magnetic domains, as suggested by transport measurements.[24,26] Recent studies on small angle twisted CrSBr also show spatially varying hysteresis behavior which is also true for our case (see SI 2). This could be due to various reasons like spatially varying strain, exchange and/or charge environment.[50] Notice that the hysteresis only starts to appear once these ‘step transitions’ are induced, see Figure S1, which is also in agreement with the previous magnetotransport work.

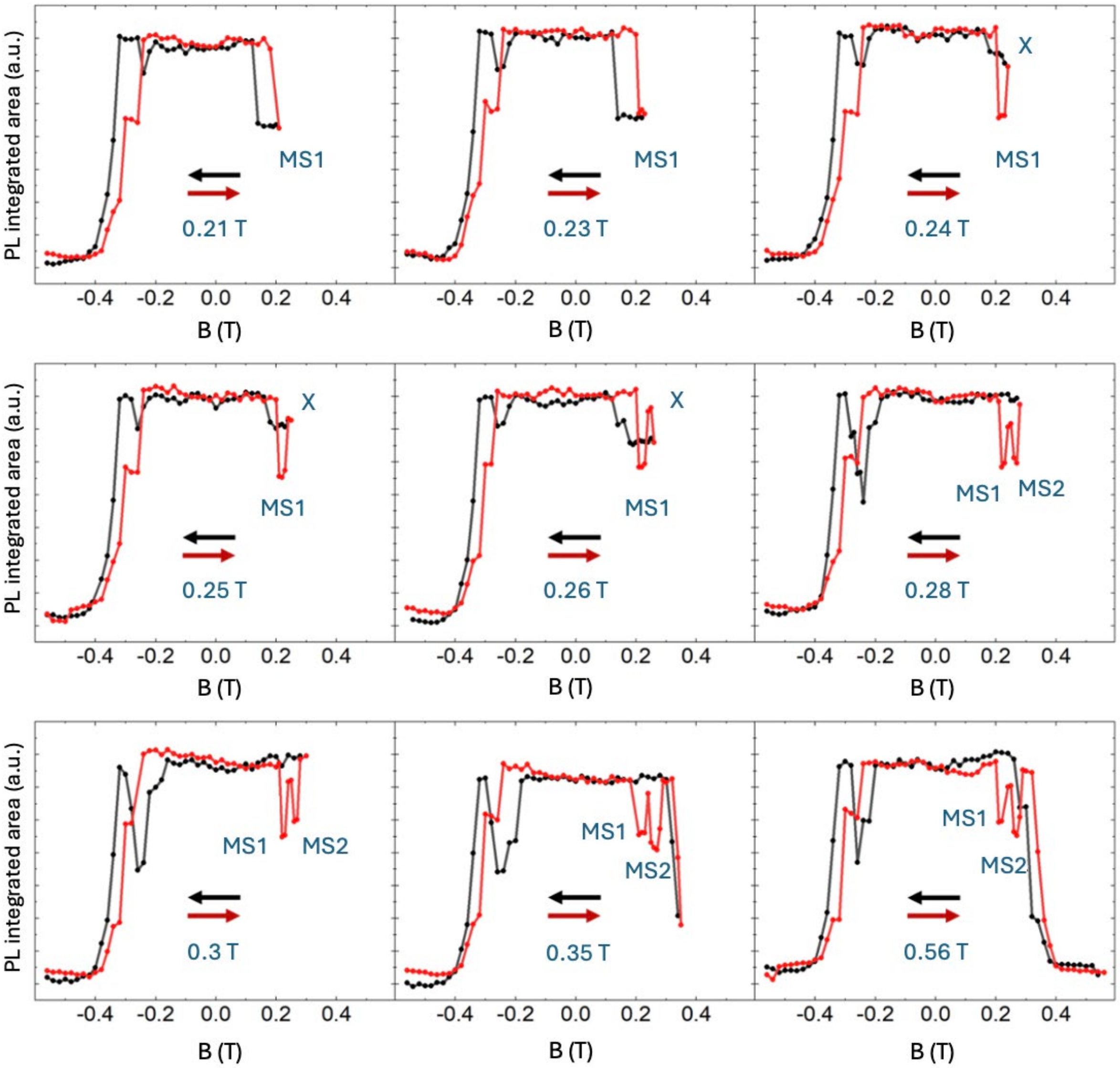

**Figure 4**. Integrated PL intensity vs. magnetic field in sequential set of cycles (from negative field-saturation to different maximum positive fields) acquired in region T of the heterostructure. On each cycle the red and black plots correspond to the forward (towards right) and backwards sweeps. The corresponding maximum positive field for each cycle is indicated for each plot.

## Degeneracy lifting of mixed state magnetic polymorphs

To elucidate the influence of the twisted monolayer on the magnetic response of the trilayer, the magnetic field sweep was progressively extended to higher positive fields, as summarized in Figure 4. The key observations from these results are as follows: first, unlike the reference trilayer, which exhibits a single mixed state, the twisted heterostructure displays two distinct mixed states—denoted MS1 and MS2 (mixed state 1 and 2)—separated by an additional, unidentified state X (see Figure 4); and second, all three transitions (AFM → MS1, MS1 → X, and X → MS2) exhibit clear hysteresis, indicating a metastable nature of these states. In the twisted region, the onset of intermediate transitions occurs at lower fields, as compared to the reference trilayer (MS1 occurs at lower field that the one of the reference, while MS2 occurs at the same field). Importantly, as the mixed states emerge at positive fields in forward sweeps, in backward sweeps the corresponding features appear at negative fields.

These features become fully formed only after both MS1 and MS2 are overcome in forward sweeps. A step-like feature and broadening also emerge within the mixed-state regime at negative fields during the backward sweep, suggesting that this regime likewise comprises multiple mixed states.

The full magnetic cycle reveals that the emergence of MS2 during the forward field sweep occurs at a similar field range to the mixed-state transition observed in the reference trilayer (Figure 5a). This suggests that MS1 and MS2 correspond to two previously degenerate magnetic polymorphs of the trilayer mixed state. Considering the eight possible Ising-like spin configurations of the trilayer (Figure 5c), the mixed state in the reference trilayer consists of two symmetry-equivalent configurations, M = ‘$\leftarrow \rightarrow \rightarrow$’ ($\bar{2}$) and ‘$\rightarrow \rightarrow \leftarrow$’($\bar{4}$). Their degeneracy originates from their identical number of AFM and FM interlayer couplings (AFM:FM = 1:1), resulting in equivalent magnetic energies in the absence of symmetry-breaking interactions. The introduction of an orthogonally twisted monolayer lifts this degeneracy through an additional twist-dependent exchange interaction with the top layer of the trilayer. Thus, in the ‘$\leftarrow \rightarrow \rightarrow$’ configuration, the top layer couples more antiferromagnetically ($>90°$) with the monolayer, whereas in the ‘$\rightarrow \rightarrow \leftarrow$’ configuration, the coupling is more ferromagnetic ($<90°$). Consequently, considering all four CrSBr layers, the two configurations possess different interlayer coupling ratios (AFM:FM = 2:1 and 1:2, respectively). Since antiferromagnetic exchange dominates at low fields, MS1 is stabilized first, while increasing magnetic field favours the higher magnetization MS2 configuration through Zeeman energy. This way, the twisted monolayer lifts the degeneracy of the mixed-state configurations, allowing us to optically distinguish the two mixed state magnetic polymorphs of the trilayer.

Theoretical spin-lattice energy calculations (adapted from Tabataba-Vakili et al.) provide further support for this interpretation as depicted in Figure 5d,e (See SI for more information).[37] In the pristine trilayer, the system follows successive transitions between stable and metastable states as the field varies. At each intersection of the energy lines of different spin configurations, the transition depends on the lowest energy state available and the number of spin flips required to reach the low energy configuration (Figure 5d,e). The presence of the twisted monolayer changes this energy scheme (Figure 5f,g). For example, it splits the energy line of the otherwise degenerate states 2 and 4 (as well as $\bar{2}$ and $\bar{4}$) resulting in the formation of two mixed states at distinct magnetic fields instead of one. The modified interlayer exchange energies also shifts the intersections of the energy curves to higher fields explaining the increased saturation fields observed experimentally. Purple line in Figure 5f,g illustrates the proposed evolution of the magnetic ground state of the system that qualitatively matches the observed experimental behaviour. Crucially, the agreement between the experiment and the theoretical predictions could allow us to extrapolate our results to systems with different number of layers (see SI 9). Finally, the step-like features near the FM–AFM transition likely indicate domain formation, as reported previously by our group [24,26], while the hysteresis at each transition arises from energy barrier between metastable configurations. The intermediate state X appears to correspond to a transient configuration between MS1 and MS2, as discussed further in the supporting information (SI 10).

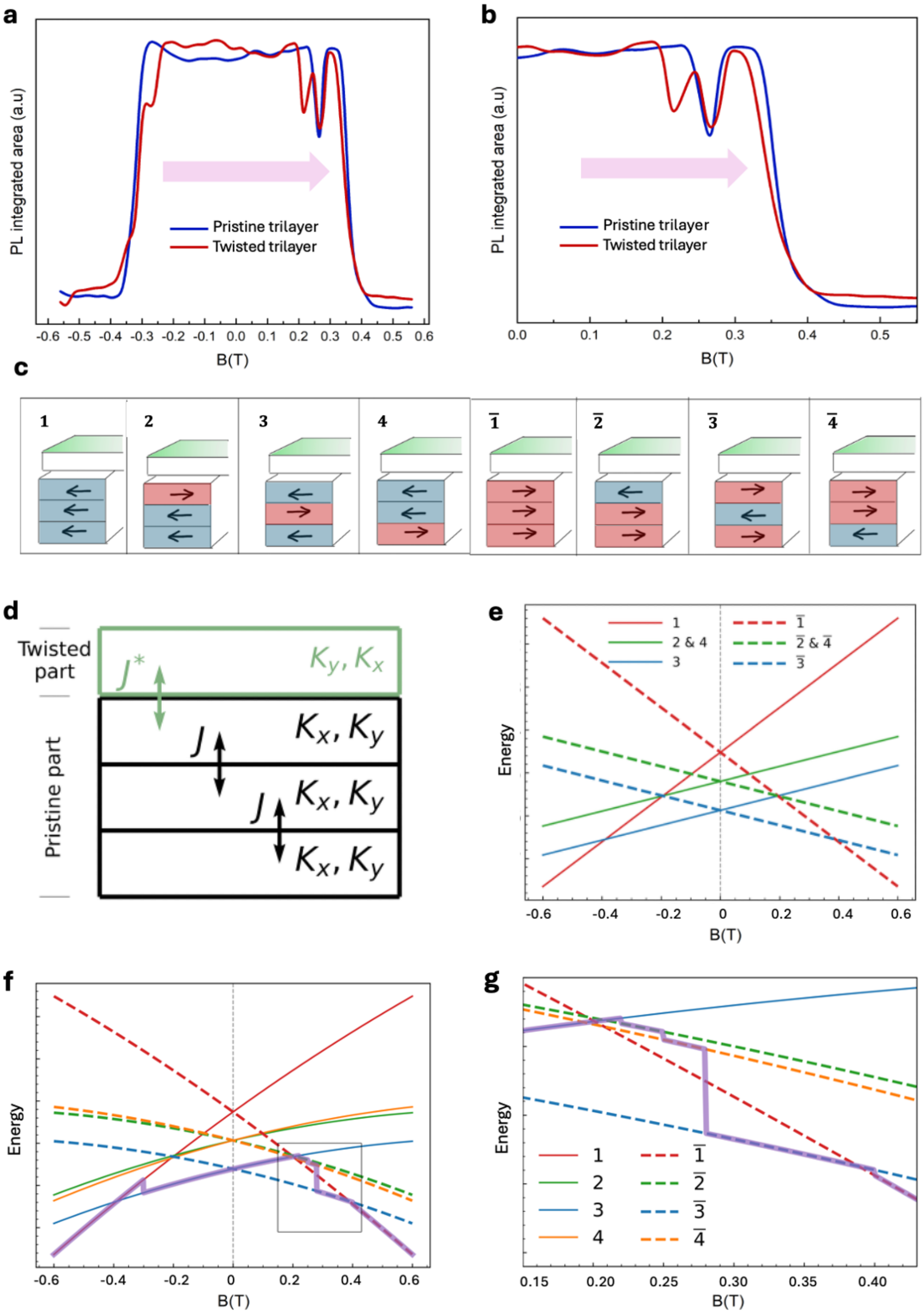

**Figure 5.** (a) Magneto-optical response of the photoluminescence (PL) integrated area throughout the forward magnetic sweep along the easy axis of the trilayer. The reference trilayer (blue) is compared with the twisted system (red). (b) A zoomed in plot of (a) for magnetic fields from 0 T to 0.55 T, highlighting the difference in the formation of intermediate flip states between the reference and the twisted trilayer. (c) Schematic representation of possible magnetic states in the twisted system, labelled from 1 to 4 and their inverse counterparts ($\bar{1}$ to $\bar{4}$). (d) Spin lattice energy calculations of the twisted

system as a function of magnetic field along the easy magnetization axes of the trilayer with $J^* = J/3$. (e) Zoom in into the region marked with the black rectangle in (c). Each line describes an energy of the system with one of eight configurations of the trilayer. Configurations are labeled in the legend of (e). The purple line is a guide of the possible evolution of the magnetic state of the system, that correspond to the experimental picture.

## Conclusions

We have demonstrated that an orthogonally twisted mono-trilayer CrSBr heterostructure enables the optical resolution and deterministic control of magnetic polymorphs arising from intermediate spin-flip transitions. In these heterostructures, the interfacial exchange of the trilayer with the twisted monolayer acts as a symmetry-breaking perturbation that lifts the degeneracy of mixed-state configurations in the trilayer, leading to their separation into distinct, metastable states with characteristic hysteretic responses. This twist-induced modification of the spin-flip sequence is fully captured by spin-lattice energy calculations, which reproduce both the splitting of degenerate states and the shift in transition fields. More broadly, our results establish twist engineering as a powerful and general mechanism to selectively stabilize and manipulate otherwise hidden magnetic states in layered antiferromagnets. This capability opens new avenues for exploiting magnetic polymorphism in spintronic and memory devices, where controllable quasi-parallel and quasi-antiparallel interfacial configurations can be selectively stabilised for functional operations. This approach is general and provides a blueprint for engineering polymorph-dependent functionalities in a wide class of van der Waals magnetic heterostructures.

## Methods

CrSBr monolayers, bilayers and trilayers (thin layers) are obtained by mechanical exfoliation from their bulk counterparts inside a glove box, under strict inert conditions. The thickness of the studied flakes was identified using optical microscopy (NIKON Eclipse LV-100 optical microscope under normal incidence) with a calibrated contrast comparison method.[28] Orthogonally twisted CrSBr heterostructures are assembled using the standard dry-transfer method, with stamps consisting of polycarbonate (PC) polymer and polydimethylsiloxane (PDMS). The whole process was performed under inert atmosphere conditions.

Micro-photoluminescence measurements were carried out on a μ-PL confocal system coupled to an attoDRY1000 cryostat and provided with a set of superconducting magnets. Inside the cryostat, the samples were placed on top of a piezoelectric three-axial stage for the accurate positioning of single flakes. A laser diode at a 520 nm wavelength with a power control driver was used as the excitation source. The diode emission was coupled to a monomode optical fiber to obtain a diffraction-limited spot with a power ranging from 0 to 100 μW. Then, backscattering was collected by means of a monomode optical fiber filtering the laser to obtain the μPL signal, which was analysed with cooled silicon back-thinned CCD attached to a spectrometer. The theoretical model and calculations are explained in the supporting information.

## ASSOCIATED CONTENT

**Supporting Information** (DOC).

## AUTHOR INFORMATION

### Corresponding Authors

***Eugenio Coronado** - *Instituto de Ciencia Molecular (ICMol), Universitat de València, 46980, Paterna, Spain*;

ORCID iD: https://orcid.org/0000-0002-1848-8791;

Email: eugenio.coronado@uv.es

***Josep Canet-Ferrer** - *Instituto de Ciencia Molecular (ICMol), Universitat de València, 46980, Paterna, Spain*;

ORCID iD: https://orcid.org/0000-0002-7221-1873;

Email: jose.canet-ferrer@uv.es

### Authors

[§]**Varghese Alapatt** - *Instituto de Ciencia Molecular (ICMol), Universitat de València, 46980, Paterna, Spain;* https://orcid.org/0009-0009-9605-3273

[§]**Andrey Rybakov** - *Instituto de Ciencia Molecular (ICMol), Universitat de València, 46980, Paterna, Spain;* https://orcid.org/0000-0002-9924-3576

**Francisco Marques-Moros** - *Instituto de Ciencia Molecular (ICMol), Universitat de València, 46980, Paterna, Spain;* https://orcid.org/0000-0001-8199-5326

**Clara Miranda-Pérez** - *Instituto de Ciencia Molecular (ICMol), Universitat de València, 46980, Paterna, Spain*; https://orcid.org/0009-0004-6386-3214

**Carla Boix-Constant** - *Instituto de Ciencia Molecular (ICMol), Universitat de València, 46980, Paterna, Spain*; https://orcid.org/0000-0003-3213-5906

**Samuel Mañas-Valero** - *Instituto de Ciencia Molecular (ICMol), Universitat de València, 46980, Paterna, Spain*; https://orcid.org/0000-0001-6319-9238

### Author Contributions

The manuscript was written through contributions of all authors. All authors have given approval to the final version of the manuscript.

### Notes

The authors declare no competing financial interest.

## ACKNOWLEDGMENT

The authors acknowledge financial support from the European Commission (ERC AdG Mol-2D 788222, FET OPEN SINFONIA 964396, the Spanish MCIN (2D-HETEROS PID2020-117152RB-100, co-financed by FEDER, 2D-SPICE PID2023-149309OB-I00, co-financed by FEDER and Excellence Unit “María de Maeztu” CEX2019-000919-M, and 2DM PID2022-137078NB-100, co-financed by FEDER), the Generalitat Valenciana (PROMETEO Program, PO FEDER Program IDIFEDER/2021/078, CIDEGENT/2018/005). This study forms part of the Advanced Materials and Quantum Communication programmes and was supported by MCIN with funding from European Union NextGenerationEU (PRTR-C17.I1) and by Generalitat Valenciana (projects MFA/2022/050, COMCUANTICA/010, and COMCUANTICA/011). V.A. acknowledges his Merit Ph.D fellowship from the Spanish MCIN. A.R. was funded by the Generalitat Valenciana (GRISOLIAP/2021/038). The authors thank Á. López-Muñoz for his constant technical support and fundamental insights.

## REFERENCES.